\documentclass[aps,prx,reprint,amsmath,amssymb,longbibliography,superscriptaddress]{revtex4-2}
\usepackage{graphicx}
\usepackage{booktabs}
\usepackage{bm}
\usepackage{xcolor}
\usepackage{hyperref}
\usepackage[capitalise]{cleveref}
\crefname{appendix}{App.}{Apps.}
\Crefname{appendix}{Appendix}{Appendices}
\usepackage{physics}

\newcommand{\normf}[1]{\left\Vert #1 \right\Vert_{\textrm{F}}}
\hypersetup{colorlinks=true,citecolor=blue,linkcolor=blue,urlcolor=blue}
\graphicspath{{figures/}}
\begin{document}

\title{Variational error-generator optimization of quantum simulation circuits}
\author{Minh C. Tran}
\affiliation{IBM Research}

\author{Lukasz Cincio}
\affiliation{Los Alamos National Laboratory, Theoretical Division, Los Alamos, NM}

\author{Kunal Sharma}
\affiliation{IBM Research}

\begin{abstract}
We propose a framework for optimizing quantum circuits using their \emph{error generators} in approximating time evolution unitaries.
The error generator, expressed in the Pauli basis, can be efficiently approximated for each part of the circuit via the Magnus expansion and accumulated for the entire evolution using Pauli propagation. 
We demonstrate the framework in choosing the optimal Trotterization sequence and, subsequently, variationally minimizing the error in approximating time evolutions.
Measuring error in the generator norm also turns each variational update into a quadratic optimization, resulting in faster descent than tensor-network alternatives.
We apply this framework to simulate several one- and two-dimensional many-body Hamiltonians with short- and long-range interactions. We consider both unitary and state-dependent settings.
In these examples, we observe several times smaller error relative to both second-order product formulas and tensor-network optimizations.
This framework offers a promising route to shallower quantum-simulation circuits through classical optimization tailored to the Hamiltonian and the target state.

\end{abstract}
\maketitle
\raggedbottom

\section{Introduction}
Simulating the time evolution $U=e^{-iHT}$ of a many-body Hamiltonian $H$ for time $T$ is a natural application of quantum computers.
Product formulas, also known as Trotterization, approximate this evolution by a sequence of rotations, each generated by a single term in $H$.
They are simple to implement, but noncommuting terms of $H$ introduce an approximation error governed by their commutators~\cite{child2021trotter}.
Keeping this error small requires dividing the evolution into many short steps, which increases the number of two-qubit gates and the circuit depth.

The error of a product formula depends on the order in which the Hamiltonian terms are applied and on the associated rotation angles.
Existing approaches exploit this dependence by optimizing the splitting coefficients~\cite{barthel2020optimized}, randomizing the ordering at each step~\cite{childs2019randomized}, or choosing orderings that preserve error cancellation~\cite{tranter2019ordering,liu2026ordering}.
Another line of work treats the circuit as an ansatz and classically optimizes its gate angles for a specific Hamiltonian~\cite{zhang2026scalable,robertson2025approximate}.
For example, Zhang et~al.~\cite{zhang2026scalable} optimize the angles to minimize the infidelity on random product states, evaluated using tensor networks.
Other methods fit the circuit to a tensor-network representation of the target unitary~\cite{gibbs2025deep,le2025riemannian} or update the gates by Riemannian optimization~\cite{kotil2024riemannian,le2025riemannian}.

These methods can substantially reduce the circuit error, but the cost of tensor-network optimization grows with the bond dimension of the evolved states.
Operator-based methods provide alternatives based on a short-time expansion of the circuit error~\cite{mansuroglu2023problem} or variational equations for the product-formula coefficients~\cite{assi2026variational}.
For longer simulations, these methods repeat optimized short blocks.
However, optimizing a block in isolation does not directly exploit cancellation between steps.
We therefore seek an inexpensive operator cost for the accumulated circuit error that avoids tensor-network contractions.

In this paper, we propose a framework for optimizing quantum simulation circuits using their \emph{error generators}.
For a circuit $V$ approximating $U$, the error generator $\Omega$ is defined by $U=Ve^{\Omega}$.
The normalized Frobenius norm $\normf{\Omega}$ approximates the square root of the process infidelity for small errors and serves as our cost function.
We store $\Omega$ by its Pauli coefficients, which lets us evaluate its norm without constructing dense operators.
The Magnus expansion gives the error generator of each short Trotter step, and Pauli propagation~\cite{begusic2025sparse,rudolph2026pauli} accumulates these contributions through the rest of the circuit.
This lets us track the error over long evolutions, provided the individual step generators remain accurate and the accumulated error stays small.

\begin{figure*}[t]
\includegraphics[width=0.85\textwidth]{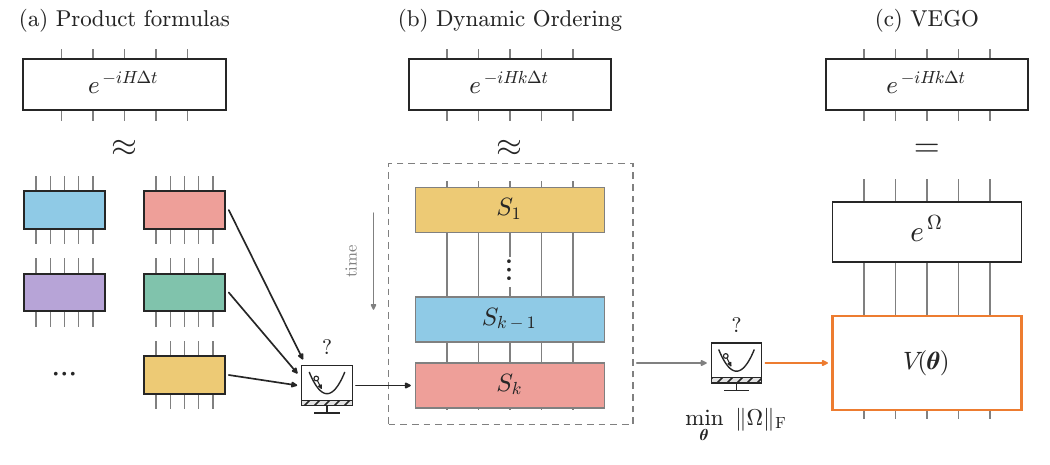}
\caption{
Framework for improving Hamiltonian simulation circuit by optimizing the gate ordering and angles using the error generators as the cost functions. (a) Different colored blocks represent alternative orderings of a product formula (PF), each approximating the same short-time evolution $e^{-iH\Delta t}$. 
(b) For a $k$-step simulation of $e^{-iHk\Delta t}$, Dynamic Ordering (DO) sequentially selects the circuit for each step from the PF candidates to minimize the accumulated error generator. 
(c) Using the circuit from DO as the starting point, Variational Error-generator Optimization (VEGO) propagates the effect of varying each gate angle to the overall error generator $\Omega$ and proposes angle updates that minimize the error.}
\label{fig:overview}
\end{figure*}

We use the error generator in two ways (\cref{fig:overview}).
First, Dynamic Ordering (DO) builds the circuit one step at a time.
At each step, it chooses an ordering from a pool of product formulas so that the new step best cancels the error accumulated so far.
Second, Variational Error-generator Optimization (VEGO) starts from the DO circuit and varies the gate angles to minimize $\normf{\Omega}$.
To first order, a small change to each angle shifts $\Omega$ by the propagated generator of that gate.
Each VEGO update is then obtained by solving a convex least-squares problem.
This quadratic update distinguishes our method from the nonconvex tensor-network-based methods~\cite{zhang2026scalable,robertson2025approximate} and their Heisenberg-picture generalizations~\cite{danna2026circuit}.
VEGO evolves no states, and the propagation of individual generators can be parallelized across CPU cores.
We also adapt VEGO to preparing a state $U\ket{0}$, where the leading infidelity is again quadratic in $\Omega$.

We demonstrate DO and VEGO on a long-range XYZ chain, a nearest-neighbor Heisenberg chain, and a two-dimensional XYZ model.
For the 50-qubit long-range chain, the combined method substantially reduces both simulation and state-preparation errors relative to fixed-order second-order product formulas and the tensor-network implementations considered here.
VEGO also reaches comparable errors in fewer optimization updates.
The same procedure reduces the error-generator norm in the nearest-neighbor models.

The outline of the paper is as follows.
\Cref{sec:objective} introduces the error generator, DO, and VEGO.
\Cref{sec:models,sec:state-dependent} present the numerical demonstrations and the extension to state preparation.
\Cref{sec:discussion} compares related methods and outlines future directions.

\section{An operator objective for circuit error}
\label{sec:objective}

Let $H$ be an $n$-qubit Hamiltonian and $U(T)=e^{-iHT}$ its unitary evolution for time $T$. Given a circuit $V$ that approximates $U(T)$, we call an anti-Hermitian operator $\Omega$ its \emph{(right) error generator} if
\begin{equation}
 U=V e^{\Omega}.
 \label{eq:generator}
\end{equation}
Since $\Tr(\Omega)$ only contributes a global phase, we assume $\Tr(\Omega)=0$ throughout the paper. 
Expanding in the basis of Pauli strings gives $\Omega=i\sum_{P\ne I}b_PP$, with real coefficients $b_P$. Our objective is to reduce its normalized Frobenius norm,
\begin{equation}
 \normf{\Omega}^2\equiv
 \frac{\operatorname{Tr}(\Omega^\dagger\Omega)}{2^n}
 =\sum_{P\ne I}b_P^2.
 \label{eq:norm}
\end{equation}
Once the Pauli coefficients $b_P$ are stored, the norm can be efficiently computed without constructing dense operators.

To the leading order, $\normf{\Omega}^2$ approximates the process infidelity
\begin{equation}
 C_{\rm pro}\equiv1-\abs{\frac{\operatorname{Tr}(V^\dagger U)}{2^n}}^2 
 = 1 - \abs{\frac{\operatorname{Tr}(e^{-\Omega})}{2^n}}^2
 \approx \normf{\Omega}^2.
 \label{eq:process-objective}
\end{equation}
 Building on generalization guarantees in quantum machine learning~\cite{caro2022generalization,caro2023outofdistribution}, Zhang et~al.~\cite{zhang2026scalable} used the average state infidelity over random product inputs as a tractable proxy for the process infidelity:
\begin{equation}
 C=\frac1{N_{\rm test}}\sum_{s=1}^{N_{\rm test}}
 \left(1-\abs{\bra{\psi_s}V^\dagger U\ket{\psi_s}}^2\right) \approx C_{\rm pro}.
 \label{eq:sample-objective}
\end{equation}
While our framework does not involve this quantity, we compute $\sqrt{C}$ for our optimized circuits as an independent validation of the resulting errors. 
See \cref{app:fidelity} for details on these approximations.

Similar to $\Omega$, we define the \emph{left error generator} $\Lambda$ by $\Lambda = V \Omega V^\dagger$ so that $U= e^{\Lambda}V$. Since $\normf{\Lambda}=\normf{\Omega}$, we can equivalently minimize the left generator norm. This is convenient for sequentially building a circuit, as described in \cref{sec:dynamic-ordering}.

Evaluating $C$ with tensor networks typically becomes rapidly more expensive as simulation time increases, because entanglement growth requires larger bond dimensions to maintain a fixed accuracy.
Instead, we minimize the error generator norm $\normf{\Omega}$ and, when feasible, independently evaluate $\sqrt C$ on $N_{\rm test}=100$ random product states. This comparison also tests the accuracy of computing $\Omega$.
Additionally, formulating the objective in terms of the error generator later enables efficient proposals to update the gate angles, as described in \cref{sec:vego}. 

To use the generator as an objective, we first need to compute it for a short product-formula step.
We later track how this error generator propagates and accumulates throughout the time evolution. 

\subsection{Error generators of product formulas}
\label{sec:pf-generators}

We write $H=\sum_{a=1}^m H_a$, where $H_a=c_aP_a$ is a Pauli string. 
A product formula approximates $U_\Delta=e^{-iH\Delta t}$ for small time $\Delta t$ by a sequence of rotations $e^{-i\theta_\ell P_\ell}$, with angles $\theta_\ell$ proportional to $\Delta t$. 
For example, a first-order product formula (PF1) with a term ordering $\pi$ is
\begin{equation}
 S_\pi=e^{-iH_{\pi(m)}\Delta t}\cdots
 e^{-iH_{\pi(1)}\Delta t}.
 \label{eq:pf1}
\end{equation}
At small $\Delta t$, the right error generator $\omega_\pi$ of $S_\pi$ can be approximated by a sum of nested commutators: 
\begin{equation}
 \omega_\pi=\frac{\Delta t^2}{2}
 \sum_{b>a}[H_{\pi(b)},H_{\pi(a)}]+O(\Delta t^3).
 \label{eq:pf1-error}
\end{equation}
Therefore, different orderings $\pi$ can produce different error generators.

Similarly, for a symmetric second-order formula (PF2), i.e.
\begin{equation}
 S_\pi^{(2)}=e^{-i\Delta t H_{\pi(1)}/2}\cdots
 e^{-i\Delta t H_{\pi(m)}}\cdots e^{-i\Delta t H_{\pi(1)}/2},
 \label{eq:pf2}
\end{equation}
the quadratic error cancels, leaving an error of order $\Delta t^3$
\begin{align}
 \omega_\pi^{(2)}&=\frac{i\Delta t^3}{24}\sum_{a=1}^{m-1}
 [H_{\pi(a)}+2R_a,[H_{\pi(a)},R_a]]\nonumber\\
& \quad \quad \quad\quad \quad \quad\quad \quad \quad\quad \quad \quad\quad +O(\Delta t^4).
 \label{eq:pf2-error}
\end{align}
where $R_a=\sum_{b>a}H_{\pi(b)}$.
Given a second-order product formula $S^{(2)}_\pi$ as the starting point, we compute its error generator $\omega_\pi^{(2)}$ up to a fixed order in $\Delta t$. 
The computation can be performed efficiently in the Pauli basis, without constructing the dense operators.

While the approximate formulas in \cref{eq:pf1-error,eq:pf2-error} are instructive, they only apply to a short-time evolution. In \cref{app:compute-omega}, we discuss their limitations and derive a complementary parameter-integral approach that can compute $\Omega$ even for a long-time evolution, provided that the parameterized error generator is small along the integration path.

\subsection{Dynamic Ordering}
\label{sec:dynamic-ordering}
To simulate the evolution for time $T = k\Delta t$ for $k\in \mathbb N$, a typical approach is to repeat a fixed product formula simulating $e^{-iH\Delta t}$ for $k$ times. 
In Ref.~\cite{childs2019randomized}, the authors suggested randomizing the ordering of the product formula at each step can induce error cancellation, thereby improving the overall accuracy. 
Here we take this idea further:
instead of repeating one formula, we can choose each new step so that its error best cancels what has already accumulated. 
Dynamic Ordering (DO) makes this choice using a pool of candidate formulas $\{S_c\}$, all approximating the same $U_\Delta = e^{-iH\Delta t}$.
For each candidate, we precompute its error generator $\omega_c$ and store it for use in the selection process.

The error generator at $k = 1$ is first initialized using the Magnus expansion of an arbitrary candidate $S_{c_1}$.
DO selects the candidates for subsequent steps iteratively as follows.
Suppose after step $k-1$, we have $V_{k-1}=S_{c_{k-1}}\cdots S_{c_1}$ that approximates $U_\Delta^{k-1}$, with left error generator $\Lambda_{k-1}$. Applying a candidate $S_c$ next gives 
\begin{align}
    V_k&=S_cV_{k-1}
    = S_ce^{-\Lambda_{k-1}}U_\Delta^{k-1}\nonumber\\
    &= U_\Delta e^{-\omega_c} e^{-\Lambda_{k-1}} U_\Delta^{k-1}\nonumber\\
    &\approx U_\Delta e^{-(\Lambda_{k-1}+\omega_c)} U_\Delta^{k-1},
    \label{eq:do-composition}
\end{align}
where we have used the first-order Magnus expansion to combine the error generators.
The objective of this step is now to choose $c$ that minimizes the norm of the combined error generator:
\begin{align}
    c_* = \arg\min_c \normf{\Lambda_{k-1}+\omega_c}.
    \label{eq:do-selection}
\end{align}

Once the best candidate $c_*$ is selected, we update the circuit and its error generator, which is then propagated through one time step to the left:
\begin{align}
    V_k &= S_{c_*} V_{k-1}, \\
    \Lambda_k &\approx U_\Delta(\Lambda_{k-1}+\omega_{c_*})U_\Delta^\dagger.
    \label{eq:do-update}
\end{align}
Numerically, the propagation in \cref{eq:do-update} uses Pauli propagation and a circuit approximation of $U_\Delta$, such as the selected $S_{c_*}$ or a higher-order product formula.

Dynamic Ordering repeats this selection procedure until $T=k\Delta t$ reaches the target time. 
The optimization is temporally local: it optimizes the choice of the next step without searching over all future possible sequences. 
Throughout the paper, our implementation of DO uses a fixed pool of 100 random-ordering second-order product formulas.
While a greedy search over a fixed candidate pool is a simple proposal rule, generating candidates that best cancel out the current accumulated error is an important future direction. 
We do not have to restrict ourselves to candidates generated from product formulas either.
The same selection principle could also compare candidates obtained from variationally optimizing different circuit ansatzes, provided that their error generators can be computed.

\begin{figure*}[t]
\includegraphics[width=\textwidth]{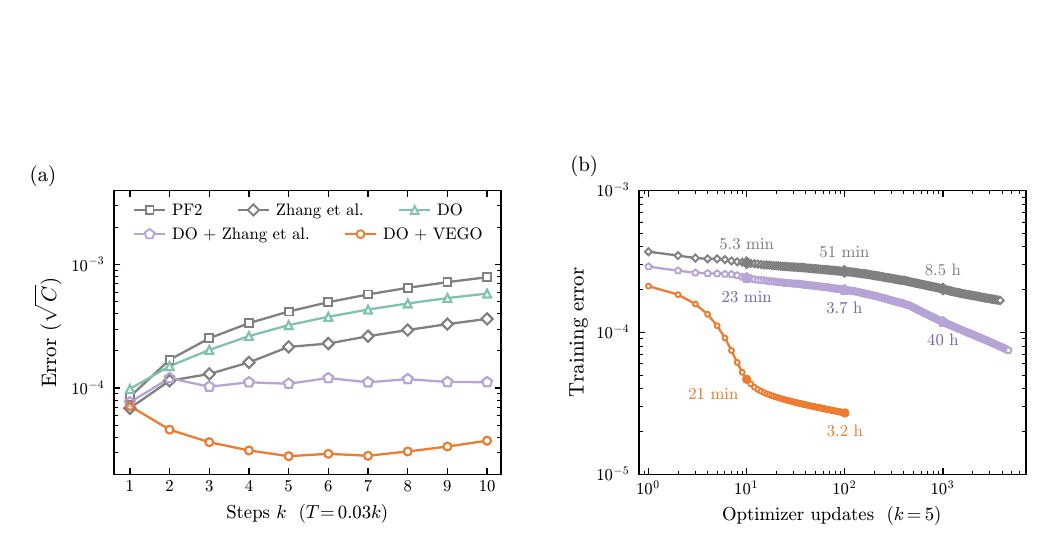}
\caption{ 
Circuit error in simulating a 50-qubit XYZ model with long-range interactions for time $T = k\Delta t$ at $\Delta t = 0.03$ and $1\leq k\leq 10$. 
(a) The measured error as a function of time steps $k$.
For each circuit, the error $\sqrt{C}$ is evaluated on 100 random product states according to \cref{eq:sample-objective}. 
The error of a standard product formula (``PF2'', gray squares) typically grows linearly with $k$.    
Using PF2 as the starting point, a tensor-network-based variational optimization of the gate angles adapted from Zhang et~al.~\cite{zhang2026scalable} (gray diamonds) reduces the error at every $k$.
Instead of using a fixed ordering, Dynamic Ordering (``DO'', green triangles) selects the best ordering at each step to minimize the accumulated error generator, which reduces the error compared to PF2. 
The same variational optimization from Zhang et al. applied to the DO ordering (purple pentagons) provides a larger error reduction than the fixed-ordering case. 
Finally, Variational Error-generator Optimization (``DO + VEGO'', orange circles) propagates and minimizes the error generators, significantly outperforming the other considered methods for $k\geq 2$.
All 5 considered methods involve the same number of 2770 unitary rotations in each Trotter step, resulting in approximately $2.8\times 10^4$ variational angles at $k = 10$.
(b) The training error as a function of optimizer updates at $k = 5$. 
While Zhang et al. minimizes $\sqrt{C}$ directly, VEGO optimizes its approximation from the norm of the accumulated error generator. 
At the same number of updates, DO + VEGO reaches a smaller error compared to the tensor-network-based alternative.
The labels indicate the projected wall-clock time for each method to reach 10, 100, and 1000 updates, respectively, on 16 cores of an AMD EPYC 9655P CPU.
}
\label{fig:pl3}
\end{figure*}

\begin{figure}[t]
\includegraphics[width=\columnwidth]{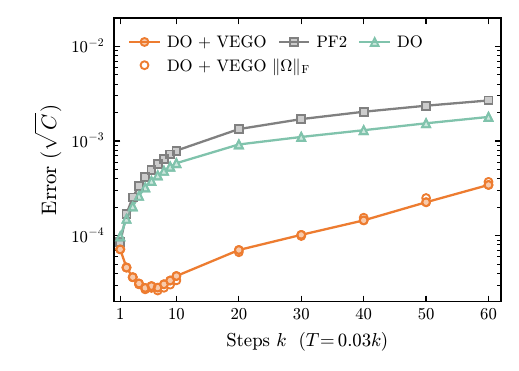}
\caption{
    Extension of the simulation error in \cref{fig:pl3} at $\Delta t = 0.03$ to more time steps.
    The circuit for each time step has 2770 unitary rotations, resulting in approximately $1.7\times 10^5$ variational angles at $k = 60$.
    Besides the independently evaluated error $\sqrt{C}$ (filled markers), the plot also includes the norm of the propagated error generator  $\normf{\Omega}$ (open orange circles), showing that it tracks $\sqrt{C}$ closely.
    We limit VEGO to 50 updates at $k\geq 20$, compared to 100 updates at $k \leq 10$.
    On 16 cores of an AMD EPYC 9655P CPU, the VEGO's optimization time per update ranges from 33 minutes at $k = 20$ to 219 minutes at $k = 60$. 
}
\label{fig:long-k}
\end{figure}

\begin{figure*}[t]
\includegraphics[width=\textwidth]{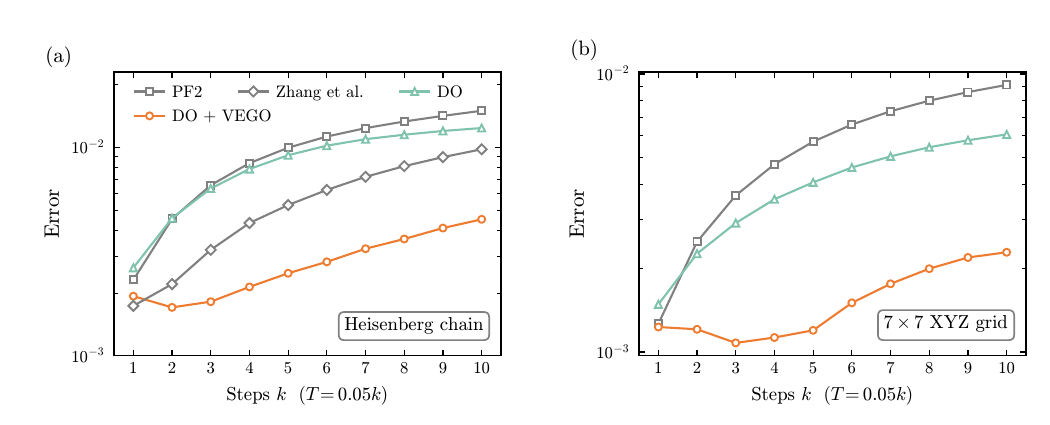}
\caption{Demonstrations of DO and VEGO in simulating the evolution of (a) a 50-qubit nearest-neighbor Heisenberg chain and (b) a 49-qubit nearest-neighbor XYZ model on a $7\times7$ square grid.
The time step is $\Delta t=0.05$ and the number of time steps is $k=1,\dots,10$.
The error of PF2, DO, and DO + VEGO are measured by $\normf{\Omega}$ and the error of Zhang et al. is measured by its cost function $\sqrt{C}$.
The plots show consistent improvements of DO (green triangles) and VEGO (orange circles) over the baseline PF2 (gray squares), similar to the results in \cref{fig:pl3}.
In the Heisenberg chain where tensor-network contractions are tractable, VEGO also outperforms the tensor-network-based optimization of Zhang et~al. (gray diamonds) in reducing the error given the same number of variational parameters.
}
\label{fig:models}
\end{figure*}

\subsection{Variational Error-generator Optimization}
\label{sec:vego}

Dynamic Ordering changes the ordering between simulation steps while keeping the rotation angles of the product formula. 
Variational Error-generator Optimization (VEGO) further adjusts those angles to minimize the accumulated generator. 

Consider a decomposition of the circuit selected by DO into Pauli rotations:
\begin{equation}
 V(\bm\theta)=G_L\cdots G_1,
\end{equation}
where $G_\ell=e^{-i\theta_\ell P_\ell}$ is a rotation by angle $\theta_\ell$ generated by a Pauli operator $P_\ell$.
The aim of VEGO is to find a set of angles
\begin{align}
    \bm{\theta}_* = \arg\min_{\bm{\theta}} \normf{\Omega(\bm{\theta})}
\end{align}
that minimizes the norm of the error generator of $V(\bm{\theta})$.

Let $B_{\ell-1}=G_{\ell-1}\cdots G_1$ be the circuit preceding gate $\ell$ and 
\begin{equation}
 Q_\ell=B_{\ell-1}^\dagger P_\ell B_{\ell-1}
 \label{eq:propagation}
\end{equation}
be the version of $P_\ell$ propagated to the right end of the circuit.
If we make a small change $\bm {\delta\theta}$ to the angles and propagate each gate generator to the right, the new circuit can be written as
\begin{align}
    V(\bm \theta + \bm{\delta\theta})
    &= V(\bm \theta)e^{-i\delta\theta_LQ_L}\cdots e^{-i\delta\theta_1Q_1}.
\end{align}
Using $V(\bm\theta)=U_\Delta^k e^{-\Omega(\bm\theta)}$, the new error generator for $V(\bm \theta + \bm{\delta\theta})$ is
\begin{align}
    \Omega(\bm \theta + \bm{\delta\theta}) \approx
    \Omega(\bm \theta) + i\sum_{\ell=1}^L \delta\theta_\ell Q_\ell,\label{eq:approx-omega-updates}
\end{align}
where we again use the first-order Magnus expansion under the assumption that both $\Omega$ and $\delta\theta_\ell$ are small.

This approximation turns the choice of $\bm{\delta\theta}$ into a least-squares problem. To discourage large angle changes, we include a damping term and minimize
\begin{align}
 \min_{\bm{\delta\theta}}\quad
 \frac12\normf{\Omega+i\sum_{\ell=1}^L\delta\theta_\ell Q_\ell}^2
 +\frac{\lambda^2}{2}\sum_{\ell=1}^L(\delta\theta_\ell)^2,
 \label{eq:fit}
\end{align}
where $\Omega$ and $Q_\ell$ are evaluated at the current angles and $\lambda\geq0$ sets the penalty. The first term seeks angle changes whose combined contribution cancels the existing generator. Differentiating with respect to each $\delta\theta_\ell$ gives the linear equations
\begin{equation}
 \sum_{m=1}^L\frac{\operatorname{Tr}(Q_\ell Q_m)}{2^n}\delta\theta_m
 +\lambda^2\delta\theta_\ell
 =\frac{i\operatorname{Tr}(Q_\ell\Omega)}{2^n},
 \label{eq:normal-equation}
\end{equation}
for $\ell=1,\ldots,L$. The overlaps $\operatorname{Tr}(Q_\ell Q_m)/2^n$ account for correlations between the corrections produced by different angles. For $\lambda>0$, these equations have a unique solution even when the propagated operators are linearly dependent.

Note that each VEGO proposal 
is obtained from solving a 
convex quadratic model of the error-generator norm, which has a unique minimizer for $\lambda > 0$. 
In contrast, the Adam gradient-descent updates used by Zhang et~al.~\cite{zhang2026scalable} for example directly optimize a generally nonconvex training cost. 
VEGO therefore finds the optimal update within the quadratic model in each iteration, while small angle changes control the validity of the approximation.

Computationally, all overlaps can be evaluated from the Pauli coefficients of $\Omega$ and $Q_\ell$, without constructing dense operators. 
After limiting the proposed angle changes, we update $\bm\theta$ and the generator, recompute the propagated operators, and repeat. 
Note that the computation of operators $Q_\ell$ can be embarrassingly parallelized across independent cores of a cluster.
In contrast, a tensor-network optimization of $\sqrt{C}$, such as that of Zhang et al.~\cite{zhang2026scalable}, obtains the gradient for each training state from a forward and a backward contraction sweep through the circuit, which proceeds gate by gate.
Each contraction is inherently sequential and can be more expensive than our operator fit when the required bond dimensions are large while the retained Pauli expansions remain sparse.

The accuracy of VEGO is limited by the low-order approximation of the Magnus expansion and truncated Pauli coefficients during the operator propagation.
In practice, we check for the convergence of VEGO with respect to these approximations by comparing the results at different approximation orders and truncation thresholds.
Additionally, comparing the independently evaluated $\sqrt{C}$ with the accumulated error generator norm $\normf{\Omega}$ provides a useful diagnostic for the quality of the approximation.

\section{Numerical demonstrations}
\label{sec:models}

We demonstrate the error-generator optimization on three examples of different complexity:
a 50-qubit long-range XYZ chain, a 50-qubit nearest-neighbor Heisenberg chain, and a 49-qubit nearest-neighbor XYZ model on a $7 \times 7$ square grid.

The first model is a 50-site XYZ chain with power-law decaying interactions and open boundary conditions:
\begin{align}
 H_{1}={}&\sum_{\substack{i<j\\j-i\leq r}} 
\frac{x_{ij} X_i X_j + y_{ij} Y_i Y_j + z_{ij} Z_i Z_j}{|i-j|^\alpha}
 +\sum_i h_i Z_i.
 \label{eq:pl3}
\end{align}
Here $X_i,Y_i,Z_i$ are Pauli matrices. 
The coefficients $(x_{ij}, y_{ij}, z_{ij}) = (\sin{a_{ij}}\cos{b_{ij}},\sin{a_{ij}}\sin{b_{ij}},\cos{a_{ij}})$ and $a_{ij}, b_{ij}$ are angles drawn uniformly and independently from $[0,\pi)$.
The interaction range is $r = 10$.
The local fields $h_i$ are drawn independently from a uniform distribution on $[-1,1)$. 
We set $\alpha=3$ in our simulation, mimicking the dipole-dipole interactions.

In \cref{fig:pl3}, we demonstrate the performance of DO and VEGO in simulating $e^{-i H_1 k \Delta t}$ at $\Delta t = 0.03$ and $1\leq k\leq 10$.
In \cref{fig:pl3}(a), we show the measured error $\sqrt{C}$ as a function of time steps $k$ for different circuit construction methods.
The error is computed by averaging over 100 random product states according to \cref{eq:sample-objective}.
The reference evolution is a fourth-order product formula at $\Delta t = 0.03$.
The baseline is a standard second-order product formula (PF2) with a fixed ordering, which typically has an error that grows linearly with $k$.
Dynamic Ordering (DO) reduces the error by selecting the best ordering among a pool of 100 random-ordering second-order product formulas at each step.
In each ordering, we keep the rotations under $X_i X_j, Y_i Y_j, Z_i Z_j$ for the same pair $(i,j)$ consecutive.
This constraint is practical: the three rotations can be implemented with at most three CNOTs, while separating them may require up to six.

The benefit of DO extends to the variational optimization of the gate angles.
We adapt the tensor-network-based optimization method of Zhang et~al.~\cite{zhang2026scalable}, which vary the gate angles to minimize the error $\sqrt{C}$ directly.
While DO reduces the error by a factor of 1.4 at $k=10$ compared to PF2, using the circuit from DO as the variational ansatz for Zhang et~al.'s method reduces the error by a factor of 3.3 compared to the same variational optimization from a fixed-ordering circuit.

In \cref{fig:pl3}(a), we also show the performance of VEGO, which produces error up to 4 times smaller than the DO-enhanced tensor-network alternative at every $k\geq 2$ (and up to 21 times smaller than the baseline PF2).
Notably, the VEGO-optimized error does not increase monotonically with $k$. Instead, the error decreases between $k = 1$ and $k = 5$, possibly due to the cancellation of errors from different time steps.

While the accumulated error generator norm $\normf{\Omega}$ that VEGO aims to minimize is approximately the same cost function as $\sqrt{C}$ of Zhang et~al.~\cite{zhang2026scalable}, the quadratic nature of the VEGO optimization allows it to arrive at a better solution faster than the tensor-network method.
In \cref{fig:pl3}(b), we show the error during training as a function of optimizer updates at $k=5$.
VEGO reached an error reduction of 82\% compared to PF2 after just 7 updates.
Meanwhile, the DO-enhanced tensor-network method requires more than 4600 updates to reach the same level of error.
For reference, the first five updates take about 2.1 minutes each for VEGO and 2.3 minutes each for DO-enhanced Zhang et~al., on 16 cores of an AMD EPYC 9655P CPU.
The labels in \cref{fig:pl3}(b) indicate the projected wall-clock time for each method to reach 10, 100, and 1000 updates, respectively.
The computation of $Q_\ell$ in VEGO is parallelizable and can benefit from a larger cluster. For example, using a 96-core node instead reduces the runtime per update to 1.1 minutes.
For these reasons, VEGO can be applied to optimize substantially larger circuits. 
In \cref{fig:long-k}, we extend VEGO to simulate $e^{-iH_1 k\Delta t}$ at $k = 60$, which involves approximately $1.7 \times 10^5$ Pauli rotations. 
The figure shows that VEGO reduces the error by approximately a factor of $8$ relative to the fixed-ordering PF2 at $k = 60$, retaining a substantial improvement in a long-time simulation.

The most suitable tensor network method often depends on the connectivity of the Hamiltonian. 
For example, matrix product states (MPS) are efficient for one-dimensional systems, while projected entangled pair states (PEPS) are more suitable for two-dimensional systems.
In contrast, the implementation of VEGO based on Pauli propagation is agnostic to the Hamiltonian connectivity.
Instead, the performance of VEGO is only indirectly affected by the locality of the Hamiltonian, manifested in the sparsity of the error generators.
In \cref{fig:models}, we test the performance of DO and VEGO on two additional models with different connectivities: a 50-qubit nearest-neighbor Heisenberg chain and a nearest-neighbor XYZ model with random couplings on a $7 \times 7$ square grid.
We defer the definitions and the numerical details to Appendix~\ref{app:models}.
For both models, we observe that VEGO consistently reduces the error compared to the baseline PF2. 
For the XYZ model on the square grid at $k = 10$ for example, VEGO reduces the error by 4 times from PF2 after 100 updates, each took about 7.6 minutes on 8 cores of an AMD EPYC 9655P CPU.

\begin{figure*}[t]
 \centering
 \includegraphics[width=\textwidth]{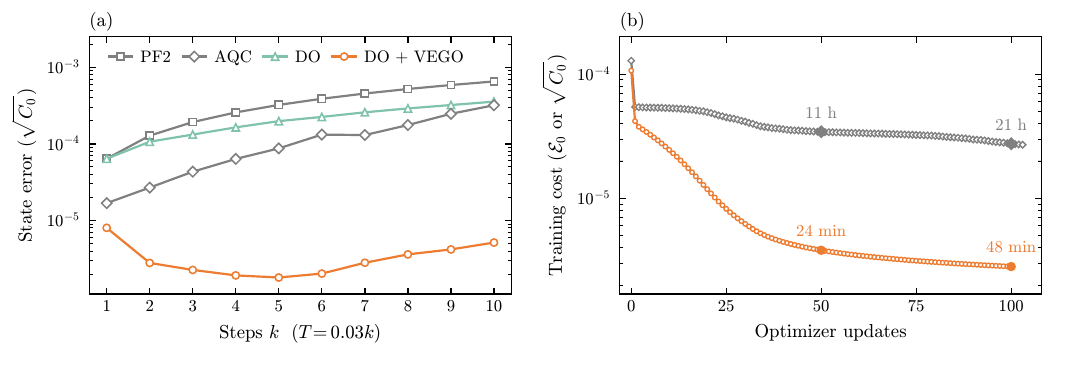}
 \caption{State-dependent optimization for the circuit approximating $e^{-iH_1 T}\ket{0}$ at $T=0.03k$ and various $k$.
 (a) 
 The error $\sqrt{C_0}$ as a function of number of time steps $k$ for PF2 (gray squares), AQC (gray diamonds), DO (green triangles), and DO + VEGO (orange circles).
For each circuit, the error $\sqrt{C_0}$ is independently evaluated against a common fourth-order product formula reference with smaller step size.
 VEGO uses 100 accepted updates for $k\leq8$, 88 for $k=9$, and 67 for $k=10$, with the latter two limited by a time budget.
AQC was run on 1 core and given at least twice VEGO's wall-clock time at each $k \geq 2$.
Our benchmark indicates its current implementation does not speed up with more threads and would have arrived at a similar result if run on 16 cores.
Meanwhile, the angle-update proposal of VEGO is parallelizable and is allowed to use up to 16 cores in this simulation.
 (b) Training costs ($\mathcal E_0$ for VEGO and $\sqrt{C_0}$ for AQC) versus optimizer updates at $k=2$.
 VEGO starts from DO and AQC starts from fixed-order PF2.
 At the same number of updates, VEGO-optimized circuits have smaller errors than those obtained from AQC.
 For reference, on the same 16-core allocation, each AQC update takes 27 times longer than a VEGO update at $k=2$ and 61 times longer at $k=10$.
 The labels indicate the projected wall-clock time for VEGO and AQC to reach 50 and 100 updates, respectively, on 16 cores of an AMD EPYC 9655P CPU.
 }
 \label{fig:state-dependent}
\end{figure*}

\section{State-dependent VEGO}
\label{sec:state-dependent}

In this section, we adapt VEGO to optimize the error in preparing $\ket{\psi} = U \ket{0}$, where $U = e^{-i H T}$ is the time evolution under a Hamiltonian $H$.
For an approximating circuit $V$ with the right error generator $\Omega$, the state infidelity is 
\begin{align}
C_0\equiv 1-\abs{\bra{0}U^\dag V\ket{0}}^2
=1-\abs{\bra{0}e^\Omega\ket{0}}^2.
\end{align}
In the limit where $\Omega$ is small, we find the leading contribution
\begin{align}
C_0 \approx \bra{0}\Omega^\dagger\Omega\ket{0}
 -\abs{\bra{0}\Omega\ket{0}}^2 \equiv \mathcal E_0^2(\Omega)
\end{align}
The infidelity can again be efficiently computed given the Pauli decomposition of $\Omega$.
We evaluate the first term in $\mathcal E_0^2(\Omega)$ by dividing Pauli strings into groups such that members of the same group  produce the same computational-basis state upon acting on $\ket{0}$.
Then $\bra{0}\Omega^\dagger\Omega\ket{0}$ is then the sum of squares of the total amplitude from each group.
The second term in $\mathcal E_0(\Omega)$ only involves diagonal Pauli strings, i.e. those consisting of only $I$ and $Z$.

While different from the error metric $\normf{\Omega}$ in the unitary case, $\mathcal E_0^2(\Omega)$ is still quadratic in $\Omega$, and so is the minimization problem.
Writing $\delta\Omega=i\sum_\ell\delta\theta_\ell Q_\ell$ as in \cref{eq:approx-omega-updates}, the state-dependent version of \cref{eq:fit} is
\begin{equation}
 \min_{\bm{\delta\theta}}\quad
 \frac{1}{2}\mathcal E_0^2(\Omega(\bm \theta) + \delta \Omega )
 +\frac{\lambda^2}{2}\sum_\ell(\delta\theta_\ell)^2.
 \label{eq:state-fit}
\end{equation}
We solve this problem with the same sparse least-squares procedure used for the state-independent fit.
The same objective $\mathcal E_0(\Omega)$ with the right error generator $\Omega$ can also be used to select the DO ordering.

\Cref{fig:state-dependent}(a) compares the resulting DO and VEGO circuits for approximating the power-law evolution $e^{-i H_1 k \Delta t}\ket{0}$ at $\Delta t = 0.03$ against the fixed-order PF2 baseline.
Also shown for comparison is the tensor-network approximate quantum compilation (AQC), implemented using Qiskit's tensor-network add-on~\cite{qiskit-addon-aqc-tensor} to optimize the PF2 rotation angles through state overlaps and their gradients.
DO uses the same pool of 100 random orderings and the fixed PF2 candidate, but now ranked using $\mathcal E_0$, and supplies the initial circuit for VEGO.
All four methods are evaluated on the same input and numerical reference, with normalized output states.
At $k=10$, VEGO reduces $\sqrt{C_0}$ from $3.56\times10^{-4}$ for DO to $5.16\times10^{-6}$ after 67 accepted updates, an improvement factor of 69.
The VEGO-optimized error is approximately 126 and 62 times smaller than PF2 and AQC, respectively.

\Cref{fig:state-dependent}(b) compares the optimization histories at $k=2$.
VEGO reaches $\mathcal E_0=2.6\times10^{-5}$ after just 9 updates, while AQC training loss $\sqrt{C_0}$ is still above $2.7\times10^{-5}$ after 100 updates.
Continuing VEGO to 100 accepted updates gives an independently evaluated error $\sqrt{C_0}=2.80\times10^{-6}$.
At $k = 2$, each of the first five VEGO updates takes about 0.48 minutes, against 12.7 minutes per AQC update on the same 16-core allocation.
The VEGO runtime increases to an average of 5.85 minutes per update at $k = 10$, while AQC updates take 5.9 hours each.
Assuming a constant update time, \cref{fig:state-dependent}(b) project the wall-clock time for VEGO and AQC at 100 updates to be approximately 48 minutes and 21 hours, respectively.

\section{Discussion}\label{sec:discussion}

Our results show that DO and VEGO, by optimizing the error generators, can guide complementary improvements in both gate ordering and rotation angles in synthesizing quantum simulation circuits.
Even without VEGO, starting tensor-network angle optimization from the DO circuit gives a smaller final sampled error than starting from a fixed-order product formula.
VEGO uses a quadratic update model and, in our benchmarks, reaches comparable simulation errors in fewer updates and less optimization time than the tensor-network alternative, while also attaining smaller final errors.

Given an approximating circuit $V$ for $U=e^{-i H T}$, Ref.~\cite{mansuroglu2023problem} minimizes the norm of an operator $D$ defined by $V = e^{-iHT - D}$, computed from a truncated Baker-Campbell-Hausdorff expansion of the circuit. 
At second order, $D$ coincides with our error generator $\Omega$ from one time step (\cref{eq:pf1-error}) and deviates at higher orders.
The idea is thus close to our optimization of $\Omega$, but the construction and its range of validity differ.
Their expansion is controlled for small $T$, so circuits approximating longer evolutions are obtained by repeating an optimized block. 
For a long-time multi-step evolution $T = k \Delta t$, we instead compute each step's error generator using the Magnus expansion and propagate it through the subsequent circuit to form the accumulated error generator (see DO for example).
This approach only requires a small $\Delta t$ for each Trotter step and a small accumulated error.
Therefore, $\Omega$ remains accurate for long evolutions, up to the Magnus and Pauli truncations discussed in \cref{app:compute-omega,app:design}.
Additionally, for large $\Delta t$, we can use the parameter integral in \cref{app:compute-omega} to compute $\Omega$ without relying on convergence of the Magnus expansion applied to $V^\dagger e^{-iHT}$.

Our implementation selects each step from a fixed pool of 100 random orderings, a small fraction of all ordering possibilities for the considered Hamiltonians.
That gap suggests potentially improving DO with a better proposal mechanism.
For nearest-neighbor chains, the method for selecting orderings in Liu et~al.~\cite{liu2026ordering} offers one possible starting point.
Their graph-based approach uses local error bounds to optimize orderings of a product formula and could be adapted to generate candidates for each DO step.
These candidates could be ranked using \cref{eq:do-selection} and the resulting full circuit optimized by VEGO.
Whether this adaptation preserves efficient candidate generation and improves the final circuit at a comparable classical runtime warrants further investigation.

 \vspace*{0.5cm}
\begin{acknowledgments}
L.C. was supported by the U.S. Department of Energy, Office of Science, Advanced Scientific Computing Research, under the Genesis Mission, Award No. DE-SC0026693, and by the Quantum Science Center (QSC), a National Quantum Information Science Research Center of the U.S. Department of Energy (DOE), as well as by the Laboratory Directed Research and Development (LDRD) program of Los Alamos National Laboratory (LANL) under project number 20260043DR.
\end{acknowledgments}
\bibliography{references}

\appendix
\crefalias{section}{appendix}
\crefalias{subsection}{appendix}
\crefalias{subsubsection}{appendix}

\section{Error-generator norm and infidelity}
\label{app:fidelity}

In this section, we show that $\normf{\Omega}^2$ approximates the process infidelity in Eq.~\eqref{eq:process-objective} when its operator norm satisfies $\norm{\Omega}\ll1$.
For the exact error generator, expanding $e^\Omega$ and using $\operatorname{Tr}\Omega=0$ and $\operatorname{Tr}(\Omega^2)=-2^n\normf{\Omega}^2$ gives
\begin{align}
 \frac{\operatorname{Tr}(e^\Omega)}{2^n}
 &=1-\frac12\normf{\Omega}^2
 +\frac{\operatorname{Tr}(\Omega^3)}{6\cdot2^n}
+O\!\left(\norm{\Omega}^2\normf{\Omega}^2\right).
\end{align}
The remainder follows from $2^{-n}|\operatorname{Tr}(\Omega^k)|\leq\norm{\Omega}^{k-2}\normf{\Omega}^2$ for $k\geq2$.
Since $\operatorname{Tr}(\Omega^3)$ is purely imaginary, it does not contribute at third order to the squared modulus.
Substituting into Eq.~\eqref{eq:process-objective} therefore yields
\begin{equation}
 C_{\rm pro}=\normf{\Omega}^2
 \left[1+O\!\left(\norm{\Omega}^2\right)\right]\approx \normf{\Omega}^2.
 \label{app:eq:process-expansion}
\end{equation}

For uniformly sampled product states, the variance bound
$1-|\langle\psi|e^\Omega|\psi\rangle|^2\leq\operatorname{Var}_\psi(-i\Omega)$
and $\mathbb E_{\rm prod}\langle-\Omega^2\rangle=\normf{\Omega}^2$ give
\begin{equation}
 \mathbb E_{\rm prod}[C]\leq\normf{\Omega}^2.
 \label{app:eq:product-bound}
\end{equation}

Zhang et~al.~\cite{zhang2026scalable} relate the product-state cost directly to process infidelity through the bound
\begin{equation}
 \frac12 C_{\rm pro}\leq\mathbb E_{\rm prod}[C]\leq C_{\rm pro}.
 \label{app:eq:product-process}
\end{equation}
They also observe close agreement between the sampled cost and process infidelity in their 40-qubit Heisenberg benchmark.
Following this numerical observation, we use
\begin{equation}
 C\approx C_{\rm pro}\approx\normf{\Omega}^2
\end{equation}
as an empirical approximation in the small-error regime.
The general bound guarantees agreement only within a factor of two for the ensemble mean and finite sampling introduces an additional uncertainty.

\section{Computation of the error generator}
\label{app:compute-omega}

Our framework requires the computation of the error generator $\Omega$ of a circuit $V$ that approximates a target $U$.
Specifically, in DO, this computation is carried out for each of the 100 candidates in the circuit pool, from which an optimal ordering sequence is selected.
This computation is also needed in VEGO at two points.
First, we need to compute the initial $\Omega$ for the starting circuit. 
Second, while we can update $\Omega$ using an iterative formula after each angle update, the tracked generator can drift away from the true generator as the optimization progresses.
When that happens, VEGO needs to recompute $\Omega$ from scratch.

In the main text, we describe the computation of $\Omega$ using the truncated Magnus expansion, which is efficient and accurate for small Trotter steps.
In this appendix, we first review this approach, including high-order approximations, in \cref{app:truncated-magnus}.
We then describe an alternative approach based on a parameter integral in \cref{app:integral-omega}, which is more suitable for larger Trotter steps.

\subsection{Truncated Magnus expansion}
\label{app:truncated-magnus}

The Magnus expansion writes a time-ordered exponential as a single exponential whose generator is a series of nested commutators.
Let $A(\tau)$ be a continuous anti-Hermitian operator-valued function on $0\leq\tau\leq t$ with $\int_0^t d\tau\,\lVert A(\tau)\rVert<\pi$.
Then we have~\cite{magnus1954exponential,blanes2009magnus,tran2021symmetry}
\begin{equation}
 \mathcal{T}\exp\Bigl\{\int_0^t d\tau\,A(\tau)\Bigr\}
 =\exp\Bigl(\sum_{j=1}^\infty\Omega_j(t)\Bigr),
 \label{app:eq:magnus-general}
\end{equation}
where the series converges and every $\Omega_j(t)$ is anti-Hermitian.
The first two terms are
\begin{align}
 \Omega_1(t)&=\int_0^t d\tau\,A(\tau),
 \label{app:eq:magnus-order1}\\
 \Omega_2(t)&=\frac12\int_0^t d\tau_1\int_0^{\tau_1}d\tau_2\,
 [A(\tau_1),A(\tau_2)].
 \label{app:eq:magnus-order2}
\end{align}
For every order there is a closed form as a sum over permutations,
\begin{align}
 \Omega_j(t)={}&\frac1{j^2}\sum_\sigma
 \frac{(-1)^{d_\sigma}}{\binom{j-1}{d_\sigma}}
 \int_0^t d\tau_1\cdots\int_0^{\tau_{j-1}}d\tau_j\nonumber\\
 &\times\bigl[A(\tau_{\sigma(1)}),\ldots
 [A(\tau_{\sigma(j-1)}),A(\tau_{\sigma(j)})]\ldots\bigr],
 \label{app:eq:magnus-order-j}
\end{align}
where the sum runs over all permutations $\sigma$ of $\{1,\ldots,j\}$ and $d_\sigma$ is the number of descents of $\sigma$, i.e.\ the number of consecutive pairs with $\sigma(k)>\sigma(k+1)$.

Applying this expansion for the particular time-ordered exponential that defines $V^\dag U$ recovers \cref{eq:pf1-error,eq:pf2-error} in the main text.
The quantity of interest is $e^\Omega=V^\dagger U$, where $V=g_M\cdots g_1$ with $g_m=e^{-i\theta_mP_m}$ and $U=e^{-iH\Delta t}$.
We therefore apply Eq.~\eqref{app:eq:magnus-general} to the ordered product
\begin{equation}
 V^\dagger U=g_1^\dagger\cdots g_M^\dagger\,e^{-iH\Delta t}.
 \label{app:eq:vdag-u}
\end{equation}
Carrying out the integrals in Eqs.~\eqref{app:eq:magnus-order1} and~\eqref{app:eq:magnus-order2} for this piecewise time-independent rotation sequence gives
\begin{align}
 \Omega_1&=-iR\Delta t,\qquad
 R\equiv H-\sum_{m=1}^M\theta_mP_m/\Delta t,
 \label{app:eq:trunc-order1}\\
 \Omega_2&=\frac{\Delta t}2\sum_{m=1}^M\theta_m[P_m,H]
 -\frac12\sum_{a<b}\theta_a\theta_b[P_a,P_b].
 \label{app:eq:trunc-order2}
\end{align}
The operator $R$ is the \emph{residual}, the amount by which the circuit's total rotation fails to reproduce $H$.
For a first-order product formula $V$, $R = 0$ and the error generator is of order $\Delta t^2$.
Truncating at this order leaves an approximation error of order $\Delta t^3$.
Likewise, for a second-order product formula $V$, both $\Omega_1 = \Omega_2 = 0$. 
The error generator is then of order $\Delta t^3$ and truncating at this order leaves an approximation error of order $\Delta t^4$.

Given a Pauli decomposition of $H$ and the generators $P_m$, the computation of $\Omega$ up to a given order is straightforward.
However, as $\Delta t$ increases, the computation of $\Omega$ requires higher-order terms in the Magnus expansion to maintain accuracy.
With the number of Pauli terms potentially growing exponentially with the number of nested layers in the commutators, the computation of $\Omega$ can become memory-intensive at large $\Delta t$.
In the next section, we describe an alternative approach to compute $\Omega$ that increases the accuracy without requiring higher-order terms in the Magnus expansion.

\subsection{Error generator from parameter integral}
\label{app:integral-omega}
This section describes an alternative approach to compute the error generator $\Omega$ that applies the Magnus expansion to a continuous rescaling factor of the circuit angles, instead of applying to the discrete evolutions in \cref{app:eq:vdag-u}.
The idea is to follow the path of the circuit as a function of a continuous parameter $s$ that scales all angles from zero to their final values and integrate the generator along that path.
Specifically, given the same circuit $V=g_M\cdots g_1$ with $g_m=\exp(-i\theta_mP_m)$ that approximates $U = e^{-iHT}$, we define a continuous path 
\begin{align}
    V(s)=g_M(s)\cdots g_1(s) \text{ with } g_m(s)=e^{-isb_mP_m},
\end{align}
where $b_m=\theta_m/T$ and $s\in[0,T]$.
Likewise, we define the target evolution along the same path as 
\begin{align}
    U(s)=e^{-iHs}.
\end{align}
Define $W(s)=V(s)^\dagger U(s)$, so that $W(T)=e^\Omega$.
Differentiating $W(s)$ with respect to $s$ gives
\begin{align}
 \frac{dW}{ds}&=E(s)W(s),
 \end{align}
 where
\begin{align}
 E(s)&=-iV(s)^\dagger HV(s)+i\sum_m b_mQ_m(s),
 \label{app:eq:integrand}
\end{align}
is the parameterized error generator along the path and
\begin{align}
Q_m(s) &= g_1^\dagger(s)\dots g_{m-1}^\dagger(s) P_m  g_{m-1}(s) \dots g_1(s)
\end{align}
are the same propagated gate generators used in proposing the angle update for VEGO.

Since $W(0)=I$, the unitary error $W(T) = e^\Omega$ is the time-ordered exponential of $E(s)$ along the path:
\begin{align}
    e^\Omega = \mathcal T \exp\Bigl\{\int_0^{T} E(s) ds \Bigr\}.
\end{align}
Applying the Magnus expansion to this time-ordered exponential gives the first two terms
\begin{align}
 \Omega_1&=\int_0^{T}E(s)\,ds,\nonumber\\
 \Omega_2&=\frac12\int_0^{T}ds_1\int_0^{s_1}ds_2\,[E(s_1),E(s_2)].
 \label{app:eq:integral-magnus}
\end{align}
Numerically, the integrals can be computed using Gauss-Legendre quadrature.

At this point, we would like to comment on the accuracy of this approach.
When $T = \Delta t$ is small and $V$ is a second-order product formula approximating a short-time evolution, 
we expect $\norm{E(s)}\Delta t = O(\norm{\Omega}) = O(\Delta t^3)$, so the Magnus term $\Omega_p$ above is of order $O(\Delta t^{3p})$.
Thus, truncating this expansion at the first order already gives an approximation error of order $O(\Delta t^6)$, while truncating at the second order gives an approximation error of order $O(\Delta t^9)$.
These scaling estimates need not hold after angle optimization, which could lead to $E(0) = -iR \neq 0$.
In general, a sufficient convergence condition for the Magnus expansion in \cref{app:eq:integral-magnus} is $\int_0^T\norm{E(s)}\,ds<\pi$~\cite{blanes2009magnus}, requiring the parameterized error generator to be small along the full rescaling path.
Still, this condition is less stringent than the requirement for the convergence of \cref{app:eq:magnus-order-j} in the previous section, which ignores the cancellation between $H$ and $-\sum_m \theta_m P_m$, and effectively constrains $\Delta t$ to a small time evolution.

A practical note is that the order of addition of the terms while computing $E(s)$ must be handled carefully to best take advantage of term cancellation in the definition of $E(s)$.
In particular, we rewrite
\begin{align}
    E(s) = &-i V(s)^\dag R V(s) \nonumber\\
    &- i \sum_{m} g_1^\dagger \dots g_{m-1}^\dagger B_m g_{m-1}\dots g_1,
\end{align}
where $R = H - \sum_m b_m P_m$ is the zeroth-order residual, $B_m = g_m^\dagger A_m g_m - A_m$, and $A_m = \sum_{r< m} b_r P_r $ is a partial sum of the rotation generators.
Only the part of $A_m$ that anticommutes with $P_m$ contributes to $B_m$. 
For small $|sb_m|$, this difference is also small, while $A_m$ can in principle be large ($\norm{A_M} \approx \norm{H}$ if $V$ is a product formula for example).
The computation of $E(s)$ can then be parallelized over $m$ by propagating each $B_m$ independently before summing them together.
A sequential, and thus non-parallelizable, alternative is to propagate $B_m$ through only $g_{m-1}$, add $B_{m-1}$, propagate both through $g_{m-2}$, add $B_{m-2}$, and so on. 
In exchange, it saves memory overhead by storing one operator at a time (or equivalently, it allows us to increase the number of Paulis kept in the computation of $E(s)$ given the same memory budget).

\section{Hamiltonians and circuit conventions}
\label{app:models}

We define the two additional Hamiltonians used in Sec.~\ref{sec:models} and specify the circuit conventions for the numerical comparisons.

Besides the long-range Hamiltonian in \cref{fig:pl3}, we consider a nearest-neighbor Heisenberg model on a 50-site open chain:
\begin{align}
 H_{2}={}&\sum_{i=1}^{49}
 \left(X_iX_{i+1}+Y_iY_{i+1}+Z_iZ_{i+1}\right)
 +\sum_{i=1}^{50}h_iZ_i,
 \label{app:eq:heis}
\end{align}
where the local fields $h_i$ are drawn independently from a uniform distribution on $[-2,2)$.

The third Hamiltonian is an XYZ model on an open $7\times7$ square grid:
\begin{align}
 H_{3}={}&\sum_{\langle i,j\rangle}
 \left(x_{ij}X_iX_j+y_{ij}Y_iY_j+z_{ij}Z_iZ_j\right)
 +\sum_i h_iZ_i,
 \label{app:eq:grid}
\end{align}
where $\langle i,j\rangle$ denotes nearest-neighbor pairs.
The coefficients $(x_{ij},y_{ij},z_{ij})$ and fields $h_i$ are sampled as in Eq.~\eqref{eq:pl3}.
We use one fixed disorder realization of each model throughout our numerical simulation.

To construct the PF2 circuits, we order the bonds and place each site's field immediately before the first bond incident on that site.
Each bond contributes its $ZZ$, $XX$, and $YY$ terms in that order.
VEGO then varies each rotation angle independently, without imposing the time symmetry of PF2.

\section{Design options}\label{app:design}

In this section, we discuss several design options in our implementation of DO and VEGO.
These options often trade accuracy for memory or runtime.
The optimal design therefore depends on both the problems at hand and available classical computing resources.

\Cref{eq:approx-omega-updates} provides a simple formula for updating the error generators given changes to the gate angles. 
This equation plays two roles in each VEGO update.
First, from this equation, we propose the optimal angle updates in \cref{eq:fit}.
Second, given the chosen angle updates $\bm{\delta \theta}$, we can use \cref{eq:approx-omega-updates} again to update the error generator $\Omega(\bm\theta)$ to $\Omega(\bm \theta + \bm{\delta \theta})$.
The quality of the first-order approximation in \cref{eq:approx-omega-updates} affects each of these two steps differently. 
An approximation error in \cref{eq:approx-omega-updates} simply leads to a sub-optimal angle update proposal.
Meanwhile, such an error would cause a drift in the updated error generator, which accumulates over updates. 
Consequently, the operator being optimized in later update no longer reflects the true error generator of the circuit.

There are two main sources for the error in \cref{eq:approx-omega-updates}: a truncation error in computing each $Q_\ell$ and an error in truncating higher-order Magnus terms.
A simple solution is to increase the number of Paulis in the decomposition of each $Q_\ell$ and the Magnus truncation order.
However, doing so also quickly increases the memory overhead, especially when the computation of $Q_\ell$ are parallelized over multiple cores. 

While the accuracy of \cref{eq:approx-omega-updates} is critical for keeping an accurate $\Omega$, 
cheaper propagated operators can be used to propose angle updates.
Along this line, we take a hybrid approach: we keep only a smaller number of Paulis in the computation of each $Q_\ell$ to be used in the angle update proposal, but compute $\Omega(\bm \theta + \bm{\delta \theta})$ using a higher memory budget. 
When updating $\Omega(\bm \theta + \bm{\delta \theta})$, instead of computing all $Q_\ell$ in parallel before assembling them, we propagate a Pauli generator through just one gate first and combine it with the next gate's Pauli generator, before propagating the combined operator further. 
This sequential approach requires us to keep track of one large operator at a time and, therefore, allows us to possibly allocate an entire node's memory to it.
The VEGO results presented in the main text keep between 1000-32000 Paulis for each $Q_\ell$, but store up to $8\times 10^5$ Paulis for the sequential update of $\Omega$.

As mentioned in \cref{app:compute-omega}, the error generator $\Omega$ can be computed either via a truncated Magnus expansion of the discrete rotations (\cref{app:truncated-magnus}) or of a continuous parameter integral (\cref{app:integral-omega}).
While the latter is more general and is applicable even when the evolution time is not small, the former is especially more efficient when $V$ is a low-order product formula.
For example, in a second-order product formula where $\Omega_1$ and $\Omega_2$ from \cref{app:eq:magnus-order1,app:eq:magnus-order2} vanish, $\Omega$ can be approximated by computing only the third-order term [\cref{eq:pf2-error}].
In our numerical experiments, since VEGO starts from a DO circuit approximating multiple small-time evolutions, which is built from second-order product formulas, we use \cref{eq:pf2-error} and Pauli propagation to initialize $\Omega$ in our VEGO implementation.
Subsequent updates of $\Omega$ are then performed using \cref{eq:approx-omega-updates} and the sequential propagation described above.
For reference, in the 50-qubit long-range XYZ model with $k = 1$ and $\Delta t = 0.21$, a sequential update takes about 36 seconds (at the $8\times 10^5$ Pauli cap).
In contrast, a fresh computation of $\Omega$ using the parameter integral takes about 15 minutes, 25 times longer, on the same hardware.
While tracking the error generator through sequential updates is computationally efficient, it can accumulate errors over many updates and may eventually drift away from the true error generator of the circuit.
Therefore, a practical design is to impose consistency checks on the tracked $\Omega$ and recompute it using the parameter integral when necessary.
For example, we can compare the tracked $\normf{\Omega}$ with an independent evaluation of $\sqrt{C}$ from \cref{app:fidelity}.
While a discrepancy alone does not necessarily indicate a drift in $\Omega$, it can motivate a recomputation and convergence checks.

\end{document}